\documentclass[10pt,twocolumn]{article}
\usepackage[a4paper,margin=1.8cm,columnsep=0.6cm]{geometry}
\usepackage{amsmath,amssymb}
\usepackage{graphicx}
\usepackage{lmodern}
\usepackage[T1]{fontenc}
\usepackage{microtype}
\usepackage{authblk}
\usepackage[colorlinks=true,linkcolor=blue,citecolor=blue,urlcolor=blue]{hyperref}

\newcommand{\avg}[1]{\langle #1\rangle}

\title{Graph and hypergraph dynamics meet at a tricritical point}
\author[1]{Lucas Diaz Celauro}
\author[1]{Pablo Balenzuela}
\author[2]{Marcelo N. Kuperman}
\affil[1]{Departamento de F\'isica, Facultad de Ciencias Exactas y Naturales, Universidad de Buenos Aires, Buenos Aires, Argentina}
\affil[2]{Centro At\'omico Bariloche and Instituto Balseiro (CNEA), CONICET, Bariloche, Argentina}
\affil[ ]{\small Corresponding author: L. Diaz Celauro, \texttt{l.diazcelauro@df.uba.ar}. P. Balenzuela, \texttt{balen@df.uba.ar}.}
\date{}

\begin{document}
\twocolumn[
\maketitle
\begin{abstract}
Dynamical processes on hypergraphs often show discontinuous transitions and bistability, while the same processes on graphs show continuous transitions. In this work we study whether the change from one behavior to the other is gradual or sharp when a single parameter interpolates between pairwise and group interactions. We find that the interpolation acts on one coefficient of the normal form at threshold, the response of a group to two active members, so that graph-like and hypergraph-like behavior meet at a tricritical point whenever the interpolation changes the sign of this coefficient and the next order is stabilizing. A zero-dimensional field theory, in which the system size plays the role of the volume, predicts a crossover window and scaling functions that become universal once we fix two metric factors. Numerically exact quasistationary distributions of finite chains for contagion, Schl\"ogl chemistry and a threshold public-goods game reproduce these amplitudes to three digits, and the same criterion predicts when no tricritical point exists. On quenched hypergraphs the tricritical point keeps its universality class and moves toward the group side, and in the range we explore the shift follows an empirical law in the number of co-members of each node.
\end{abstract}
\vspace{0.3cm}
]

In many systems in nature and society the interactions involve more than two individuals at once. Infections spread in households and classrooms, opinions form in discussion groups, and chemical reactions often require the encounter of several molecules. Hypergraphs and simplicial complexes provide a framework to describe these group interactions~\cite{Battiston2020}, and a plethora of works has shown that they change the nature of collective transitions. Contagion on simplicial complexes and hypergraphs shows discontinuous transitions, bistability and hysteresis~\cite{Iacopini2019,deArruda2020,Landry2020,StOnge2021,FerrazDeArruda2021}, triadic coupling makes synchronization abrupt~\cite{Skardal2019,Skardal2020}, and group interactions modify consensus and cooperation~\cite{Neuhauser2020,AlvarezRodriguez2021}. When the same processes take place on graphs, with pairwise interactions only, the transitions are continuous. Real systems, however, combine both kinds of interaction, and it is not clear how much group interaction a system needs before it stops behaving as a graph.

There are two possible answers. Any amount of group interaction could make the transition discontinuous, as a nonlinear incidence does in compartmental epidemic models~\cite{Liu1986}, or the change could take place at a finite value of the group component. In the present work we show that the second answer holds and that the boundary is a tricritical point. A companion paper contains the complete analysis~\cite{companion}. Tricritical points in absorbing-state dynamics are well known~\cite{Grassberger1982,Lubeck2006}, and the theory of tricritical directed percolation (TDP) provides their universality class and exponents. It is also known that group interactions can make transitions discontinuous. What the interpolation adds, and what we regard as the contribution of this work, is the mechanism that leads from one regime to the other. We identify the quantity that controls the change of order, the second difference of the group interaction, and from it we obtain a criterion for the existence or absence of the tricritical point, its position for groups of any size, the amplitudes of its finite-size scaling and its shift on quenched structures. It is not the intention of this Letter to classify all higher-order dynamics. Its more modest goal is to show that a single coefficient decides whether the boundary exists, where it lies and how it moves, and to verify these predictions in several microscopic models.

We consider an interaction $G$ that a group exerts on one of its members and that depends on the states of the other members. Any such interaction splits into a part that is linear in those states and a remainder, $G=G_{\rm lin}+(G-G_{\rm lin})$. The linear part is equivalent to pairwise interactions on the projected multigraph~\cite{Neuhauser2020}, so only the remainder distinguishes a hypergraph from a graph. We interpolate in two ways. In the substitution scheme each group acts as $G_A=(1-p)G_{\rm pair}+pG_{\rm group}$, and $p$ runs from the graph ($p=0$) to the hypergraph ($p=1$). In the nonlinearity scheme $G_{\rm lin}$ stays fixed and a parameter controls the remainder, so that the threshold does not move. The mixture must act inside each system, at the level of each group. If we chose a graph or a hypergraph for the whole network at random, each realization would remain at one of the extremes, and the average over realizations would be a linear combination of both that cannot show a transition.

\begin{figure*}[t]
\centering
\includegraphics[width=0.92\textwidth]{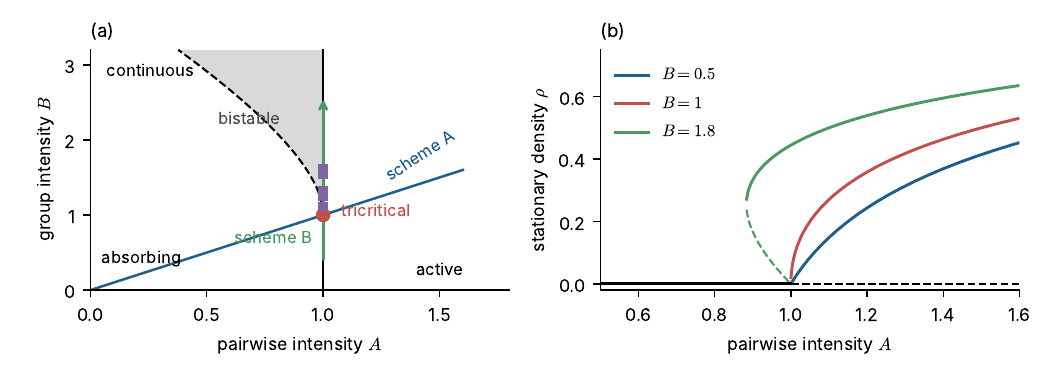}
\caption{(a) Mean-field phase diagram of Eq.~\eqref{eq:AB} in the plane of the pairwise and group intensities. The vertical line is the threshold, the dashed curve is the saddle-node and the shaded area is the bistable region. The substitution scheme is a ray from the origin and the nonlinearity scheme moves along the threshold line. Squares mark the tricritical points that we measure on quenched hypergraphs with at least twelve co-members per node. (b) Stationary density for three values of $B$, with stable (solid) and unstable (dashed) branches.}
\label{fig:plane}
\end{figure*}

We start from a stochastic dynamics of binary nodes on a 3-uniform hypergraph in which each node belongs to $m$ triangles. An active node becomes inactive at unit rate, and an inactive node becomes active at rate $\sum_{\Delta\ni i}G(j)$, where $j\in\{0,1,2\}$ is the number of active co-members in triangle $\Delta$ and $G(0)=0$. This is SIS contagion with an arbitrary group kernel. In mean field the density $\rho$ of active nodes obeys
\begin{equation}
\dot\rho=-\rho+(1-\rho)\left(A\rho+B\rho^2\right),
\label{eq:AB}
\end{equation}
with a pairwise intensity $A=2mG(1)$ and a group intensity $B=m[G(2)-2G(1)]$, which measures what a triangle adds, beyond the sum of the separate effects, when its two co-members are active. Close to threshold Eq.~\eqref{eq:AB} takes the normal form
\begin{equation}
\dot\rho=a\rho+b\rho^2-c\rho^3,\qquad a=A-1,\quad b=B-A,\quad c=B .
\label{eq:nf}
\end{equation}
The sign of $b$ is due to the competition of two effects with opposite signs. On the one hand, the group reinforcement $B$ favors activation when two co-members are active. On the other hand, saturation subtracts $A$, since part of the nodes that could become active are already active. For $b<0$ the transition at $a=0$ is continuous and belongs to directed percolation (DP), as on a graph. For $b>0$ the active branch appears through a saddle-node at $A_{\rm sn}=2\sqrt{B}-B$, below threshold, and the transition is discontinuous with a bistable region. Both regimes meet at the tricritical point $A=B=1$, where $c=1>0$ stabilizes the branch and the density grows as $\sqrt{a}$ instead of $a$. Figure~\ref{fig:plane} shows this phase diagram. The substitution scheme with $G_{\rm pair}(j)=\beta j$ and $G_{\rm group}(j)=\beta\delta_{j,2}$ follows a ray $B/A=p/[2(1-p)]$ that crosses the tricritical point at $p^*=2/3$. The nonlinearity scheme with $G(j)=\lambda j^{\nu}$ moves along the threshold line with $B/A=2^{\nu-1}-1$ and crosses it at $\nu_t=2$.

The same structure holds for groups of any size. On an $n$-uniform hypergraph we write the activation kernel as $\lambda g(j)$, with $g(1)=1$ and $j$ the number of active co-members. Since the factorial moments of the binomial distribution of $j$ are $\binom{n-1}{k}\rho^k$, the mean activation rate of an inactive node is $m\lambda\sum_k\binom{n-1}{k}\Delta^kg(0)\rho^k$, where $\Delta^kg(0)$ are the forward differences of $g$ at the origin. We multiply this rate by $1-\rho$ and collect powers~\cite{SM}. With $x=m\lambda(n-1)$, so that $a=x-1$, we obtain
\begin{equation}
\begin{aligned}
b&=x\left[\tfrac{n-2}{2}\,\Delta^2g(0)-1\right],\\
c&=x\left[\tfrac{n-2}{2}\,\Delta^2g(0)-\tfrac{(n-2)(n-3)}{6}\,\Delta^3g(0)\right].
\end{aligned}
\label{eq:n}
\end{equation}
The quadratic coefficient depends only on $\Delta^2g(0)=g(2)-2g(1)$, that is on the response of the group to exactly two active co-members. This allows us to state a criterion within mean field. We consider a family of kernels, normalized so that $\Delta g(0)=1$, that depends continuously on one parameter and starts from a graph-like end with $b<0$, as both of our schemes do. The family contains a tricritical point if and only if $\Delta^2g(0)$ reaches the value $2/(n-2)$, where $b$ changes sign, and $c>0$ at that point. The group channel must therefore contribute at the order of pairs of active co-members, the path must cross $b=0$, and the next order must be stabilizing. For the linear interpolations that we study the first condition implies the second, but this need not hold for an arbitrary path. For $g(j)=j^{\nu}$ the tricritical exponent is $\nu_t(n)=1+\log_2[(n-1)/(n-2)]$, which takes the values $1.585$ for $n=4$ and $1.415$ for $n=5$, with $c>0$ in all cases. Larger groups thus need a weaker nonlinearity to behave as hypergraphs. The criterion also tells us when the tricritical point is absent. A group that acts only when all its other members are active enters at order $\rho^{n-1}$ and leaves $b$ untouched for $n\ge4$, so bistability can only appear through an isolated active branch. A public-goods game with synergy produces $b>0$ but also $c<0$, and its bistability does not emerge from the inactive state either.

In a finite system there is no sharp tricritical point but a crossover window around the mean-field value, and we locate it through the scaling. Near threshold the density obeys the Langevin equation $d\rho=(a\rho+b\rho^2-c\rho^3)\,dt+\sqrt{\Gamma\rho/N}\,dW$, with $\Gamma\simeq2$ for contagion. Its response functional is that of TDP~\cite{Lubeck2006,Janssen2005} in zero dimensions, with the number of nodes $N$ in the role of the volume, and power counting is exact since there are no spatial integrals. At the tricritical point the density scales as $N^{-1/3}$ and the lifetime as $N^{2/3}$, while on the graph side DP leads to $N^{-1/2}$ and $N^{1/2}$~\cite{LubeckJanssen2005}. The couplings $a$ and $b$ have scaling dimensions $2/3$ and $1/3$, so the crossover exponent is $1/2$ and the interpolation parameter has a window of width $N^{-1/3}$ around its tricritical value. The density follows
\begin{equation}
\rho\,N^{1/3}\left(\frac{c}{\Gamma}\right)^{1/3}=\mathcal{F}(s_a,s_b),
\label{eq:scaling}
\end{equation}
with $s_a=a(N/\Gamma)^{2/3}c^{-1/3}$ and $s_b=b(N/\Gamma)^{1/3}c^{-2/3}$, and the moment ratio $\avg{\rho^2}/\avg{\rho}^2=\mathcal{M}(s_a,s_b)$ follows a similar form. The rescaling that defines $s_a$ and $s_b$ removes every other parameter from the Langevin equation, so the whole functions $\mathcal{F}$ and $\mathcal{M}$ are universal once the metric factors $c$ and $\Gamma$ enter the scaling variables, and the microscopic details only add corrections of relative order $N^{-1/3}$~\cite{SM}. Each model has its own $c$ and $\Gamma$, which we compute from its mean-field drift and its noise at threshold, so the comparison between models involves no fitted parameter. The window corresponds to $|s_b|$ of order one, that is $|b|\sim c^{2/3}(\Gamma/N)^{1/3}$. With $N=10^4$ nodes we cannot distinguish values of $|b|$ below about $0.06$ from the tricritical point.

\begin{figure*}[t]
\centering
\includegraphics[width=0.95\textwidth]{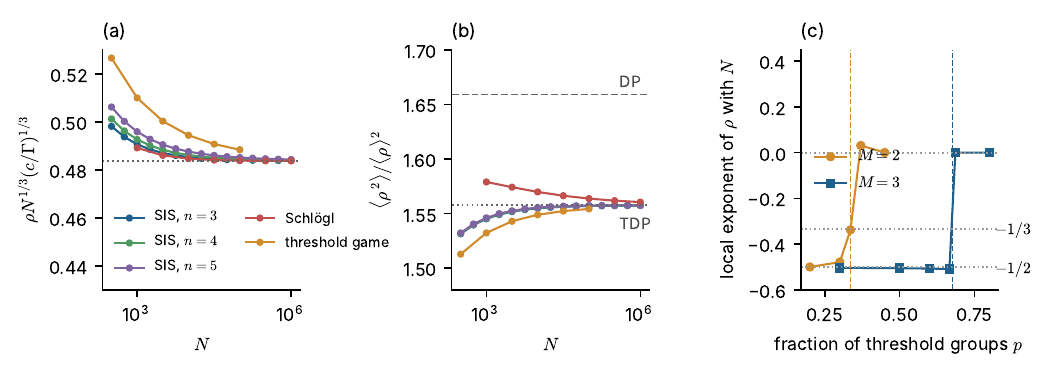}
\caption{Numerically exact quasistationary distributions of finite chains at the tricritical point of five models, with the metric factors of each model absorbed in the scaling variables. (a) Rescaled density of Eq.~\eqref{eq:scaling}, which approaches the universal amplitude $0.4836$ (dotted line). (b) Moment ratio, which approaches the TDP value $1.5577$ and differs from the DP value $1.659$. (c) Local exponent of the cooperator density with $N$ at threshold in the threshold game, for a reward that needs two ($M=2$) or three ($M=3$) cooperators. Dashed lines mark the predicted tricritical point $p^*$ for $M=2$ and the onset $p_b$ of the isolated active branch for $M=3$.}
\label{fig:univ}
\end{figure*}

To verify these predictions we compute the quasistationary distribution~\cite{Dickman2002} of the birth-death chains that describe three different microscopic models at finite $N$. We obtain it to machine precision from the dominant eigenvector of the generator, without stochastic sampling. The first model is SIS on annealed $n$-uniform hypergraphs with $n=3,4,5$ and $N$ up to $10^6$. The curves of $\rho N^{1/3}$ cross at $\nu=1.5849$ for $n=4$ and at $\nu=1.4150$ for $n=5$, in agreement with $\nu_t(n)$. The second model is a mixture of Schl\"ogl's first and second models~\cite{Schlogl1972,Grassberger1982}, with the reactions $X\to2X$, $2X\to3X$, $X\to0$, $2X\to X$ and $3X\to2X$ in a volume $\Omega$. Here the competition in $b$ takes a very concrete form, since two molecules that meet either produce a third one or annihilate. This chain has no exclusion and includes reverse reactions, so it differs from SIS at the microscopic level. The third model is a public-goods game among $n=4$ players with Fermi imitation and rare mutation, which mixes a linear game with a threshold game that rewards a group when at least $M$ of its members cooperate. Here the order parameter is the fraction of cooperators, and mutation acts only from cooperation to defection, so the state without cooperators remains absorbing~\cite{SM}. As we can see in Figs.~\ref{fig:univ}(a) and~\ref{fig:univ}(b), at their respective tricritical points the five cases converge to the same values. An extrapolation in $N^{-1/3}$ of the four cases that reach $N=10^6$ leads to $\mathcal{F}(0,0)=0.4836\pm0.0001$ and $\mathcal{M}(0,0)=1.5577\pm0.0001$, where the uncertainty is the spread between models, while the DP value of the moment ratio is $1.659$. The game, which reaches $N=10^5$, lies within $0.2\%$ of these values.

The threshold game also puts the criterion to test. The reward enters the gain of cooperation only when exactly $M-1$ co-players cooperate. For $M=2$ it contributes to the first difference of the gain and changes the sign of $b$ at $p^*=0.336$, with $c=2.02>0$, and the exact chain shows the $N^{-1/3}$ regime at that point [Fig.~\ref{fig:univ}(c)]. For $M=3$ it contributes only to the second difference, $b$ stays negative for every $p$, and the exponent remains at the DP value $-1/2$ until an isolated cooperative branch reaches the threshold at $p_b\simeq0.676$. There the exponent jumps to zero without any tricritical regime. Two games that look alike, and that become discontinuous at large $p$, thus differ in the existence of the tricritical point, in agreement with Eq.~\eqref{eq:n}.

\begin{figure}[t]
\centering
\includegraphics[width=\columnwidth]{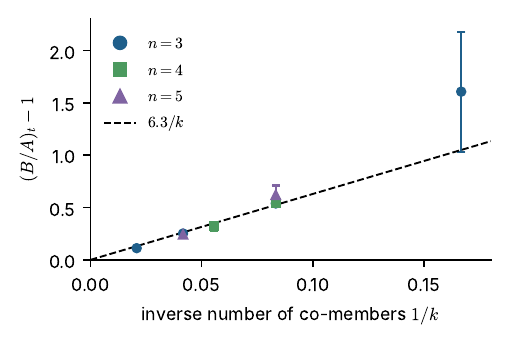}
\caption{Excess of the tricritical ratio over its mean-field value on quenched random $n$-uniform hypergraphs, obtained from the measured drift with $N=10^5$, as a function of the inverse number of distinct co-members per node. The dashed line is the empirical law $6.3/k$.}
\label{fig:quenched}
\end{figure}

Real hypergraphs are quenched, and dynamical correlations then renormalize the coefficients of Eq.~\eqref{eq:nf}. We simulate SIS on random $n$-uniform hypergraphs with $N=10^5$ nodes and an exact continuous-time algorithm~\cite{Cota2017}, and we measure the conditional drift $\avg{\dot\rho\,|\,\rho}$ along relaxation trajectories, from which we extract $a$, $b$ and $c$. We call effective tricritical point the point where $b$ vanishes on the line $a=0$. Two control cases without correlations recover the mean-field value of $b$ within $0.03$, well below the shifts that we report~\cite{SM}. The effective tricritical point survives with $c\simeq0.7>0$ and moves toward the group side, to $\nu_t=2.34\pm0.05$ for triangles with $m=6$. Quasistationary simulations~\cite{deOliveira2005} with $N$ between $4000$ and $64000$ cross at heights $0.49$ and $0.47$, with moment ratios $1.57$ and $1.59$. These values are compatible with the TDP amplitudes and not with the DP moment ratio, although we have not measured the exponents directly. The shift is due to the fact that correlations make $b$ more negative. Active nodes tend to cluster, so the triangles with two active co-members seem to surround nodes that are already active, and the group reinforcement on inactive nodes becomes weaker. In Fig.~\ref{fig:quenched} we plot the excess of the tricritical ratio over its mean-field value as a function of the number $k=(n-1)m$ of distinct co-members per node. In the range that we explore ($n=3,4,5$ and $k$ between $12$ and $48$) the points collapse and follow $(B/A)_t-1\simeq6.3/k$, while the point with $k=6$ lies above this law, within its large error. We present this law as an exploratory observation, since we do not have a derivation of the prefactor or of the weak dependence on $n$. It is worth mentioning that a neutral renewal of the structure brings the tricritical point back to its mean-field value once the renewal becomes comparable to recovery, and that within heterogeneous mean field a hyperdegree distribution with a divergent third moment removes it~\cite{SM}.

The vanishing of a normal-form coefficient along the interpolation is not restricted to absorbing-state dynamics, although the universality class then changes. In the $q$-voter model with independence~\cite{Castellano2009,Nyczka2012} the pairwise channel does not move the magnetization on average, so only the nonlinearity scheme can change the order of the transition, and it does so at a tricritical point for $q\ge6$, with amplitudes of a different class~\cite{SM}.

We have analyzed a simple interpolation between pairwise and group interactions in several dynamics. We have shown that the response of a group to two active members decides whether the passage from pairwise to group dynamics changes the order of the transition, that the resulting tricritical point has a universal finite-size behavior, and that this behavior persists, with a shift, on quenched structures. A system with a moderate group component behaves as a graph, and hypergraph-like behavior appears only beyond the tricritical point. We do not claim that every passage from pairwise to group dynamics goes through a tricritical point. Our result is a condition for the interpolations and the stabilization that we specify. There is however a caveat. Our quantitative statements rely on mean-field or locally tree-like structures, where the zero-dimensional theory is exact. TDP has upper critical dimension three~\cite{Lubeck2006,Grassberger2006}, and in spatially embedded systems with strong correlations the boundary could change class or disappear. The behavior of group interactions in such systems, and the role of the response to two active members in empirical hypergraphs, are questions that we plan to address in future work.

\end{document}


\maketitle

In this Supplemental Material we derive the mean-field criterion for groups of arbitrary size, we discuss the universality of the zero-dimensional scaling functions and the way we fix the metric factors, and we describe the microscopic models, the numerical methods and the results that the Letter only mentions. Throughout this text we distinguish three meanings of the tricritical point. The mean-field tricritical point is the point $a=b=0$ of the deterministic normal form. In a finite system there is no sharp point, and the tricritical point becomes a crossover window centered at the mean-field value. On a quenched hypergraph we call effective tricritical point the point where the coefficient $b$ of the measured drift vanishes on the line $a=0$.

\section{Finite differences}
\label{sec:fd}

We consider an $n$-uniform hypergraph in which each node belongs to $m$ groups of size $n$. An inactive node becomes active at a rate $\lambda\sum_{\Delta\ni i}g(j_\Delta)$, where $j_\Delta$ is the number of active nodes among its $n-1$ co-members in group $\Delta$ and $g(0)=0$, and an active node becomes inactive at unit rate. In mean field the co-members are active with probability $\rho$, independently, so $j$ follows a binomial distribution with parameters $n-1$ and $\rho$. We write $g$ in terms of its forward differences at the origin, $\Delta^kg(0)=\sum_{l=0}^{k}(-1)^{k-l}\binom{k}{l}g(l)$, which leads to $g(j)=\sum_{k\ge1}\binom{j}{k}\Delta^kg(0)$. Since the factorial moments of the binomial distribution are $\avg{\binom{j}{k}}=\binom{n-1}{k}\rho^k$, the mean activation rate of an inactive node is
\begin{equation}
m\lambda\avg{g(j)}=m\lambda\sum_{k=1}^{n-1}\binom{n-1}{k}\Delta^kg(0)\,\rho^k ,
\end{equation}
and the density of active nodes obeys
\begin{equation}
\dot\rho=-\rho+(1-\rho)\,m\lambda\sum_{k=1}^{n-1}\binom{n-1}{k}\Delta^kg(0)\,\rho^k .
\label{eq:mfn}
\end{equation}
We normalize the kernel so that $\Delta g(0)=g(1)=1$ and we define $x=m\lambda(n-1)$, so that the linear term is $x\rho$ and the threshold is $x=1$. The terms of order $\rho^2$ come from the second difference and from the product of $-\rho$ with the linear term, and those of order $\rho^3$ come from the third difference and from the product of $-\rho$ with the quadratic term. Collecting powers we obtain $\dot\rho=a\rho+b\rho^2-c\rho^3+O(\rho^4)$ with
\begin{equation}
a=x-1,\qquad b=x\left[\frac{n-2}{2}\,\Delta^2g(0)-1\right],\qquad c=x\left[\frac{n-2}{2}\,\Delta^2g(0)-\frac{(n-2)(n-3)}{6}\,\Delta^3g(0)\right].
\label{eq:abc}
\end{equation}
For $n=3$ the third difference does not enter and we recover the coefficients of the Letter with $A=x$ and $B=x\,\Delta^2g(0)/2$.

The criterion follows from Eq.~\eqref{eq:abc}. We consider a family of normalized kernels $g_s$ that depends continuously on a parameter $s$ and starts from a graph-like end with $b<0$. On the threshold $x=1$ the sign of $b$ changes when $\Delta^2g_s(0)$ crosses the value $2/(n-2)$, and the point where it does so is a mean-field tricritical point when $c>0$ there. The three hypotheses are therefore that the group channel contributes to $\Delta^2g(0)$, that the family crosses the value $2/(n-2)$, and that the next order is stabilizing. In the substitution scheme with $g=(1-p)j+p\,\delta_{j,2}$ for $n=3$ the normalized second difference is $p/(1-p)$, which crosses $2$ at $p^*=2/3$. In the nonlinearity scheme with $g=j^{\nu}$ we have $\Delta^2g(0)=2^{\nu}-2$ and $\Delta^3g(0)=3^{\nu}-3\cdot2^{\nu}+3$, which leads to $\nu_t(n)=1+\log_2[(n-1)/(n-2)]$ and to $c=1.098$ for $n=4$ and $c=1.267$ for $n=5$ at the tricritical point. For a group that acts only when all its co-members are active, $g=(1-p)j+p\,\delta_{j,n-1}$, the group channel contributes only to differences of order $n-1$, so for $n\ge4$ it does not change $b$ and the family never crosses $b=0$.

\section{Universal scaling}
\label{sec:univ}

Close to threshold the density obeys the Langevin equation
\begin{equation}
d\rho=\left(a\rho+b\rho^2-c\rho^3\right)dt+\sqrt{\Gamma\rho/N}\,dW .
\end{equation}
With $\rho=\ell u$ and $t=T\tau$, where $\ell=(\Gamma/cN)^{1/3}$ and $T=(N/\Gamma)^{2/3}c^{-1/3}$, it becomes
\begin{equation}
du=\left(s_au+s_bu^2-u^3\right)d\tau+\sqrt{u}\,dW',\qquad s_a=a\left(\frac{N}{\Gamma}\right)^{2/3}c^{-1/3},\quad s_b=b\left(\frac{N}{\Gamma}\right)^{1/3}c^{-2/3}.
\label{eq:u}
\end{equation}
Equation~\eqref{eq:u} has no parameter other than $s_a$ and $s_b$. Its quasistationary distribution is therefore a universal function of the two scaling variables, and so are the whole functions $\mathcal{F}(s_a,s_b)=\avg{u}$, $\mathcal{M}(s_a,s_b)=\avg{u^2}/\avg{u}^2$ and the rescaled lifetime $\tau/T$, not only their values at the origin. The microscopic details of each model enter in two ways. On the one hand, they fix the metric factors $c$ and $\Gamma$, which we compute analytically from the mean-field drift and from the sum of the birth and death rates at threshold (Table~\ref{tab:metric}). On the other hand, they add terms that the rescaling makes irrelevant. A quartic term in the drift or a density dependence of the noise, $\Gamma(\rho)=\Gamma(1+\gamma_1\rho)$, contribute corrections of relative order $\rho\sim N^{-1/3}$, and the discreteness of the birth-death process contributes corrections of order $1/(N\rho)\sim N^{-2/3}$. The leading corrections are thus of order $N^{-1/3}$.

\begin{table}[h]
\centering
\small
\begin{tabular}{lcccccc}
\toprule
Model & tricritical point & $c$ & $\Gamma$ & $\mathcal{F}$, largest $N$ & $\mathcal{F}$, $N\to\infty$ & $\mathcal{M}$, $N\to\infty$\\
\midrule
SIS, $n=3$ & $\nu_t=2$ & $1$ & $2$ & $0.4838$ & $0.4836$ & $1.5577$\\
SIS, $n=4$ & $\nu_t=1.5850$ & $1.098$ & $2$ & $0.4840$ & $0.4836$ & $1.5577$\\
SIS, $n=5$ & $\nu_t=1.4150$ & $1.267$ & $2$ & $0.4843$ & $0.4836$ & $1.5577$\\
Schl\"ogl & $\nu=1$ & $1$ & $2$ & $0.4837$ & $0.4835$ & $1.5578$\\
Threshold game, $M=2$ & $p^*=0.3356$ & $2.023$ & $1.01$ & $0.4884$ & $0.4827$ & $1.5597$\\
\bottomrule
\end{tabular}
\caption{Metric factors and amplitudes of the five models at their tricritical points. We compute $c$ and $\Gamma$ from the mean-field equations, without fitted parameters. The largest size is $N=10^6$ for SIS and Schl\"ogl and $N=10^5$ for the game. The extrapolation is a linear fit in $N^{-1/3}$ over the four largest sizes.}
\label{tab:metric}
\end{table}

\begin{figure}[h]
\centering
\includegraphics[width=0.9\textwidth]{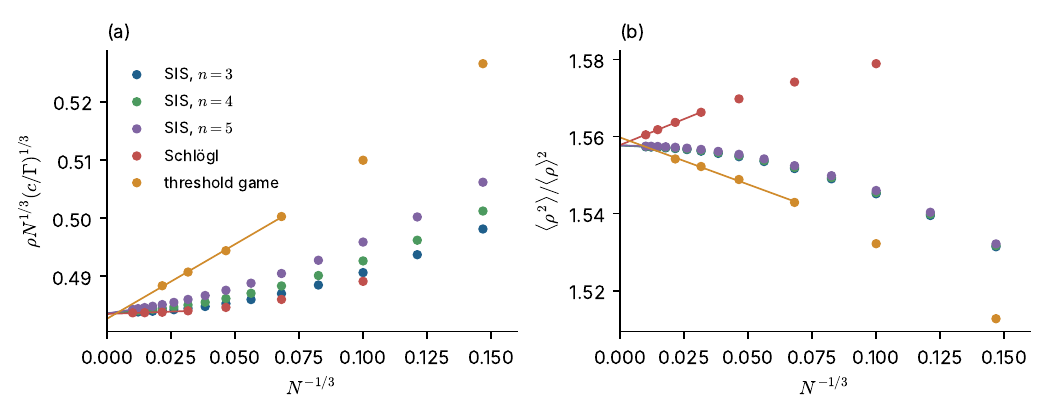}
\caption{Corrections to scaling at the tricritical point of the five models. (a) Rescaled density and (b) moment ratio as a function of $N^{-1/3}$. The lines are linear fits over the four largest sizes of each model.}
\label{fig:extrap}
\end{figure}

To quote the amplitudes we extrapolate each model to $N\to\infty$ with a linear fit in $N^{-1/3}$ over its four largest sizes (Fig.~\ref{fig:extrap}). The four models that reach $N=10^6$ give $\mathcal{F}(0,0)=0.4836\pm0.0001$ and $\mathcal{M}(0,0)=1.5577\pm0.0001$, where the uncertainty is the spread between models. The threshold game, which reaches only $N=10^5$ and has the largest corrections, gives $0.4827$ and $1.5597$, within $0.2\%$ of these values. The agreement to three digits that we quote in the Letter refers to these extrapolated values. The crossover window corresponds to $|s_b|$ of order one, that is $|b|\sim c^{2/3}(\Gamma/N)^{1/3}$, which for $c=1$, $\Gamma=2$ and $N=10^4$ gives $|b|\simeq0.06$.

\section{Microscopic models}
\label{sec:models}

For each model we write the birth-death chain of the number $n$ of active units, with rates $w_\pm(n)$, and we compute its quasistationary distribution as the dominant eigenvector of the generator restricted to the transient states. We use shift-invert Arnoldi iteration with a tolerance of $10^{-12}$, so the results carry no statistical error. From the distribution we obtain $\avg{\rho}$, the moment ratio and the lifetime $\tau=1/[w_-(1)P(1)]$.

In the SIS model on annealed $n$-uniform hypergraphs each susceptible node draws, in each of its $m$ groups, $n-1$ co-members at random among the other $N-1$ nodes. The number of infected co-members then follows a hypergeometric distribution, and $w_+(n)=(N-n)\,m\sum_j P(j\,|\,n)\,\lambda j^{\nu}$, with recovery $w_-(n)=n$. We fix $x=m\lambda(n-1)=1$. At threshold birth and death balance, so $\Gamma=2$.

In the Schl\"ogl model we consider the reactions $X\to2X$ at rate $\lambda_1$, $2X\to3X$ at rate $\lambda_2$, $X\to0$ at unit rate, $2X\to X$ at rate $\mu_1=1$ and $3X\to2X$ at rate $\mu_2=1$ in a volume $\Omega$. The rates are $w_+(n)=\lambda_1n+\lambda_2n(n-1)/\Omega$ and $w_-(n)=n+\mu_1n(n-1)/\Omega+\mu_2n(n-1)(n-2)/\Omega^2$, and we cut the chain at $n=6\Omega$, far above the active branch. In mean field $\dot x=(\lambda_1-1)x+(\lambda_2-\mu_1)x^2-\mu_2x^3$, so $b=\lambda_2-\mu_1$ is the difference between the pair reactions that create and that destroy a molecule. The nonlinearity scheme fixes $\lambda_1=1$ and varies $\lambda_2=\nu$, with the tricritical point at $\nu=1$. The substitution scheme uses $\lambda_1=s(1-p)$ and $\lambda_2=sp$, with threshold $s=1/(1-p)$ and tricritical point at $p^*=1/2$. At threshold $\Gamma=\lambda_1+1=2$ and $c=\mu_2=1$.

The threshold game takes place in groups of $n=4$ players. A cooperator with $k$ cooperating co-players obtains, relative to a defector in the same situation, the gain
\begin{equation}
d(k)=(1-p)\left[\frac{r}{n}-1-\gamma k\right]+p\left[B\,\delta_{k,M-1}-1\right],
\end{equation}
which mixes a linear public-goods game with a redundancy cost $\gamma=0.5$ and a threshold game that delivers a benefit $B=1$ to the group when at least $M$ members cooperate. The order parameter $\rho$ is the fraction $x$ of cooperators. In each update a randomly chosen player compares its payoff with that of another random player and, if this player uses the other strategy, imitates it with the Fermi probability $\{1+\exp[-\Delta\Pi/T]\}^{-1}$, with $T=0.5$, and cooperators also turn into defectors at a rate $\mu=0.01$. We include mutation only in this direction, so the state without cooperators remains absorbing. The rates are $w_+(n)=(N-n)\,n\,\Phi(f)/(N-1)$ and $w_-(n)=n\,(N-n)\,\Phi(-f)/(N-1)+\mu n$, where $\Phi(z)=1/(1+e^{-z/T})$ and $f(x)$ is the average of $d(k)$ over a binomial $k$ with parameters $n-1$ and $x=n/N$. The mean-field drift is $\dot x=x(1-x)\tanh[f(x)/2T]-\mu x$. We use the full Fermi rule, not its weak-selection limit, and we obtain $a$, $b$ and $c$ from a polynomial fit of the drift divided by $x$ at small $x$. The threshold $r_c(p)$ follows from $a=0$, which requires $f(0)=2T\,{\rm artanh}\,\mu$, and the noise at threshold is $\Gamma=1+\mu$. For $M=2$ we find $p^*=0.3356$, with $r_c=6.080$ and $c=2.023$, close to the value $\gamma/(\gamma+B)=1/3$ that we obtain without mutation. For $M=3$ the coefficient $b$ stays negative for every $p$, and the isolated cooperative branch reaches the threshold at $p_b\simeq0.676$.

\section{Drift method}
\label{sec:drift}

On quenched hypergraphs we measure the coefficients of the normal form directly. We build random $n$-uniform hypergraphs with $N=10^5$ nodes in which every node belongs to exactly $m$ groups, and we simulate SIS with an exact continuous-time algorithm that keeps one list of groups for each number of active members. We start many relaxation trajectories from several initial densities, discard an initial transient, and stop each trajectory when it reaches $\rho=0.25$ or becomes absorbed. For each value of the number of active nodes we record the time spent there and the numbers of activation and deactivation events, which give the conditional drift $A(\rho)=\avg{\dot\rho\,|\,\rho}$ and the conditional noise. We fit $A/\rho=a+b\rho-c\rho^2+d\rho^3$ in $0.004\le\rho\le0.1$, with weights proportional to $\sqrt{\rho\,T(\rho)}$, where $T(\rho)$ is the time spent at density $\rho$. For each $\nu$ we locate the line $a=0$ by linear interpolation in the rate $x$ and evaluate $b$ there, and we obtain the effective tricritical exponent $\nu_t$ from the condition $b=0$ by linear interpolation in $2^{\nu}$.

Two sources of bias could affect these coefficients. The discreteness of the dynamics contributes corrections of order $1/(N\rho)$, which stay below $3\times10^{-3}$ since $N\rho\ge400$ in the fitted range, well below the shifts of $b$ that we report, between $0.1$ and $0.5$. The finite fitting window and the initial transients could also bias the fit. To quantify this effect we apply the method to two cases in which the correlations should almost vanish. With a fast neutral renewal of the structure ($\epsilon=30$, see Sec.~\ref{sec:renewal}) at the mean-field tricritical point we obtain $a\simeq0$, $b\simeq-0.017$ and $c\simeq1.005$, against $0$, $0$ and $1$ in mean field. With $n=4$ and $m=60$, that is $k=180$ co-members per node, we obtain $b\simeq-0.025$ at the mean-field tricritical point, consistent with the small shift that the empirical law $6.3/k$ predicts. The method therefore resolves shifts of $b$ well below those that we attribute to correlations.

The evidence that the effective tricritical point belongs to the TDP class comes from quasistationary simulations, not from measured exponents. For triangles with $m=6$ at $\nu=2.345$ the curves of $\rho N^{1/3}$ for $N=4000$, $16000$ and $64000$ cross at $x^*\simeq0.992$, at heights $0.49$ and $0.47$, with moment ratios $1.57$ and $1.59$. These values are compatible with the TDP amplitudes $0.484$ and $1.558$ and incompatible with the DP moment ratio $1.659$. Table~\ref{tab:quenched} lists the effective tricritical points.

\begin{table}[h]
\centering
\begin{tabular}{cccccc}
\toprule
$n$ & $m$ & $k=(n-1)m$ & $\nu_t$ & mean-field $\nu_t$ & $(B/A)_t-1$\\
\midrule
3 & 3 & 6 & $2.85\pm0.23$ & 2 & $1.61\pm0.57$\\
3 & 6 & 12 & $2.34\pm0.05$ & 2 & $0.54\pm0.03$\\
3 & 12 & 24 & $2.17\pm0.04$ & 2 & $0.25\pm0.02$\\
3 & 24 & 48 & $2.08\pm0.01$ & 2 & $0.11\pm0.01$\\
4 & 4 & 12 & $1.82\pm0.01$ & 1.585 & $0.54\pm0.03$\\
4 & 6 & 18 & $1.73\pm0.02$ & 1.585 & $0.32\pm0.04$\\
5 & 3 & 12 & $1.62\pm0.03$ & 1.415 & $0.62\pm0.09$\\
5 & 6 & 24 & $1.50\pm0.01$ & 1.415 & $0.24\pm0.03$\\
\bottomrule
\end{tabular}
\caption{Effective tricritical points on quenched random $n$-uniform hypergraphs with $N=10^5$. The last column is the excess of the tricritical ratio over its mean-field value, $(n-2)\Delta^2g(0)/2-1$ evaluated at $\nu_t$.}
\label{tab:quenched}
\end{table}

\section{Structural renewal}
\label{sec:renewal}

In the neutral renewal of the structure each triangle, at rate $\epsilon$, chooses another triangle at random and the two exchange one random member each. The exchange preserves the number of groups of every node and does not depend on the states, so it interpolates between the quenched hypergraph ($\epsilon=0$) and the annealed one ($\epsilon\to\infty$). With $m=6$, $N=2\times10^4$ and $\epsilon$ between $0$ and $10$, the drift method gives an effective tricritical exponent that follows $\nu_t(\epsilon)=2+\Delta_0/(1+\epsilon/\epsilon^*)$, with $\Delta_0=0.36\pm0.02$, $\epsilon^*=1.3\pm0.2$ and $\chi^2$ per degree of freedom equal to $0.6$. A tentative interpretation is that correlations relax through two parallel channels, the state dynamics, with a time of the order of the recovery time, and the renewal, with a time $1/\epsilon$. This form then follows, and $\epsilon^*$ is the intrinsic relaxation rate of the correlations.

\section{Hyperdegree heterogeneity}
\label{sec:het}

We consider an annealed 3-uniform hypergraph in which the number $k$ of triangles of a node follows a distribution $P(k)$, and we write $\rho_k$ for the density of active nodes with $k$ triangles. A random co-member of a node has $k$ triangles with probability $kP(k)/\avg{k}$, so the probability that it is active is $\theta=\sum_kkP(k)\rho_k/\avg{k}$. In heterogeneous mean field $\dot\rho_k=-\rho_k+(1-\rho_k)\,k\,\varphi(\theta)$, with $\varphi(\theta)=A'\theta+B'\theta^2$, $A'=2G(1)$ and $B'=G(2)-2G(1)$. The stationary densities are $\rho_k=k\varphi/(1+k\varphi)$, and the self-consistency condition for $\theta$ becomes, after expanding in powers of $\varphi$,
\begin{equation}
\avg{k}\,\theta=\avg{k^2}\varphi-\avg{k^3}\varphi^2+\avg{k^4}\varphi^3-\dots
\end{equation}
At first order we obtain the threshold $A'\avg{k^2}/\avg{k}=1$. At second order the coefficient vanishes when $B'/A'=R$, with $R=\avg{k^3}\avg{k}/\avg{k^2}^2$, which for $G(j)=\lambda j^{\nu}$ leads to $\nu_t=\log_2(2+2R)$. At third order the branch is stable at the tricritical point only if $\avg{k^4}\avg{k^2}<2\avg{k^3}^2$. For a homogeneous hypergraph $R=1$ and the condition holds. For a power-law distribution $P(k)\sim k^{-\gamma}$ with $\gamma\le4$ the third moment diverges with the cutoff, $R\to\infty$, and $\nu_t\to\infty$, so the transition is graph-like for every finite $\nu$. For $4<\gamma<5$ the ratio $R$ is finite but the fourth moment diverges, the condition fails, and the point $b=0$ is no longer tricritical. These statements hold within heterogeneous mean field on annealed hypergraphs. We have not tested them on quenched heterogeneous hypergraphs, where hubs make the drift poorly described by a cubic polynomial.

\section{The q-voter model}
\label{sec:qvoter}

We include this example to show that the vanishing of a normal-form coefficient along the interpolation also appears in a model without absorbing state, with a different symmetry and a different noise. In the $q$-voter model with independence, an agent acts independently with probability $\varepsilon$ and flips its opinion with probability $1/2$. Otherwise it looks at $q$ group-mates and flips with probability $g(j)$, where $j$ is the number of group-mates that hold the opposite opinion and $g(q)=1$. With $c$ the fraction of agents in one opinion and $h(c)$ the average of $g(j)$ over a binomial $j$ with parameters $q$ and $c$, mean field gives $\dot c=(1-\varepsilon)[(1-c)h(c)-c\,h(1-c)]+\varepsilon(1/2-c)$. In terms of the magnetization $m=2c-1$ the drift is odd, $\dot m=(1-\varepsilon)P(m)-\varepsilon m$, with $P(m)=P_1m+P_3m^3+P_5m^5+\dots$ The threshold is $\varepsilon_c=P_1/(1+P_1)$, and the transition is continuous for $P_3<0$ and discontinuous for $P_3>0$, so the tricritical point is $P_3=0$ with $P_5<0$.

Since $P$ is linear in $g$, and the linear voter kernel $g=j/q$ gives $P\equiv0$, the pairwise channel does not move the magnetization on average. In the substitution scheme $g=(1-p)j/q+p\,\delta_{j,q}$ the coefficients are proportional to $p$, so the order of the transition is that of the unanimous $q$-voter for every $p>0$. It is continuous for $q\le4$, marginal for $q=5$ and discontinuous for $q\ge6$, in agreement with Ref.~\cite{Nyczka2012}, and only the threshold depends on $p$. In the nonlinearity scheme $g=(j/q)^{\nu}$ the value $\nu=1$ is the linear voter and $\nu\to\infty$ is the unanimous rule. There is a tricritical point only for $q\ge6$, at $\nu_t=10.52$, $8.68$, $7.80$, $7.27$, $6.91$, $6.65$ and $6.45$ for $q=6,\dots,12$.

\begin{figure}[h]
\centering
\includegraphics[width=0.9\textwidth]{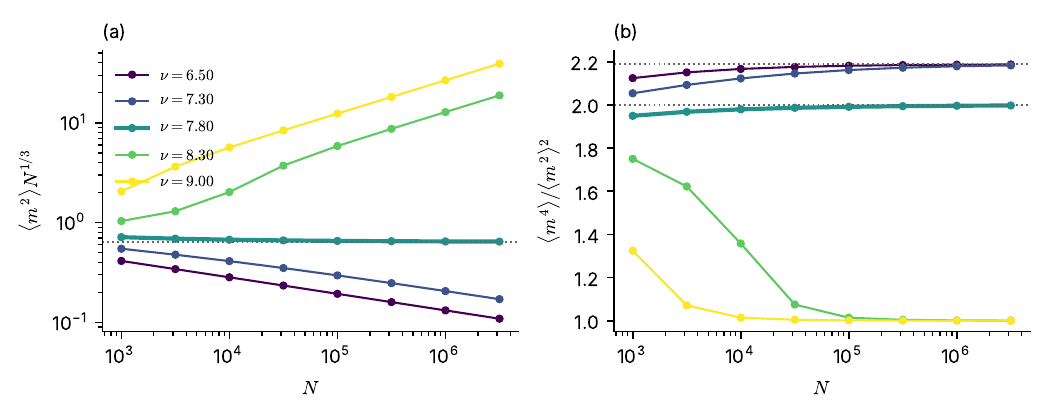}
\caption{Exact stationary distributions of the $q$-voter model with independence for $q=8$, at the threshold $\varepsilon_c(\nu)$. (a) Rescaled second moment of the magnetization, with the zero-dimensional prediction $0.641$ at the tricritical point (dotted line). (b) Moment ratio, which approaches $2.188$ on the continuous side, $2$ at $\nu_t=7.80$ and $1$ on the discontinuous side.}
\label{fig:qvoter}
\end{figure}

At finite $N$ the chain has no absorbing state, and we compute its stationary distribution exactly from detailed balance. The zero-dimensional theory predicts $P(m)\propto\exp[-NE\,m^6/(3D)]$ at the tricritical point, with $E=-(1-\varepsilon_c)P_5$ and $D$ the noise intensity at $m=0$, which leads to $\avg{m^2}N^{1/3}=(3D/E)^{1/3}\Gamma(1/2)/\Gamma(1/6)=0.641$ for $q=8$ and to $\avg{m^4}/\avg{m^2}^2=2$. On the continuous side $P(m)\propto\exp(-{\rm const}\,Nm^4)$, which leads to $\avg{m^2}\sim N^{-1/2}$ and to the ratio $\Gamma(1/4)^2/[4\Gamma(3/4)^2]=2.188$. Figure~\ref{fig:qvoter} shows that the exact results for $q=8$ up to $N=3\times10^6$ approach these values, with $\avg{m^2}N^{1/3}=0.646$ at the largest size. The window in $\nu$ scales as $N^{-1/3}$, as in the absorbing case, although the exponents and the amplitudes are different.

